\documentclass[conference]{IEEEtran}
\IEEEoverridecommandlockouts

\usepackage{cite}
\usepackage{amsmath,amssymb,amsfonts}
\usepackage{algorithmic}
\usepackage{graphicx}
\usepackage{textcomp}
\usepackage{xcolor}
\usepackage{tikz}
\usepackage{graphicx}

\def\BibTeX{{\rm B\kern-.05em{\sc i\kern-.025em b}\kern-.08em
    T\kern-.1667em\lower.7ex\hbox{E}\kern-.125emX}}

\usepackage{tabularray}
\usepackage{multirow}
\usepackage{enumitem}
\usepackage{stfloats}
\usepackage{tablefootnote}
\usepackage{placeins}
\usepackage{color,soul}
\usepackage{threeparttable}
\usepackage[percent]{overpic}
\usepackage{circuitikz}
\usepackage[caption=false,font=footnotesize]{subfig}

\title{An Open-Source CMOS ASIC for I/Q Based Electrode-Skin Impedance Mismatch Extraction}

\author{
\IEEEauthorblockN{
Imasha Nethmal\textsuperscript{\textdagger1},
Lohan Atapattu\textsuperscript{\textdagger1},
Erandee Jayathilaka\textsuperscript{\textdagger1},
Sajitha Madugalle\textsuperscript{\textdagger1},\\
Avishka Herath\textsuperscript{1},
Kithmin Wickremasinghe\textsuperscript{2},
Simon L. Kappel\textsuperscript{3},
Nilan Udayanga\textsuperscript{4},
Chamira U. S. Edussooriya\textsuperscript{1}
}

\vspace{0.3cm}

\IEEEauthorblockA{
\textsuperscript{1}Department of Electronic and Telecommunication Engineering, University of Moratuwa, Sri Lanka.\\
\textsuperscript{2}Department of Electrical and Computer Engineering, University of British Columbia, Vancouver, Canada.\\
\textsuperscript{3}Department of Electrical and Computer Engineering, Aarhus University, Denmark.\\
\textsuperscript{4}Cirtec Medical Corporation, USA.\\
\vspace{-0.5cm}
\textsuperscript{\textdagger}These authors contributed equally to the work.
}
}

\begin{document}

\maketitle

\begingroup
\renewcommand{\thefootnote}{}
\footnotetext{%
    This is the author's version of the article that has been
    accepted for presentation at the 38th IEEE International
    Conference on Microelectronics (ICM 2026).

    \par
    \copyright~2026 IEEE. Personal use of this material is permitted.
    Permission from IEEE must be obtained for all other uses,
    in any current or future media, including reprinting/republishing
    this material for advertising or promotional purposes, creating
    new collective works, for resale or redistribution to servers
    or lists, or reuse of any copyrighted component of this work
    in other works.
}
\endgroup

\begin{abstract}

Motion-induced variations in electrode–skin impedance (ESI) introduce artifacts that overlap spectrally with physiological signals in wearable biosignal recordings. Adaptive filtering can suppress these artifacts using a suitable reference signal. This work presents a fully differential analog integrated circuit (IC) for continuous ESI mismatch extraction using a driven-right-leg (DRL) injected stimulus. The proposed signal path comprises a fully differential active-RC bandpass filter followed by two differential multiplier channels for analog I/Q demodulation. Implemented in the open-source SkyWater 130 nm CMOS process, the proposed circuits employ a fully differential operational amplifier as the core building block, achieving a simulated 100 dB DC gain, 2.3 MHz unity-gain bandwidth, 91 dB CMRR at 1~kHz, and 500 $\mu$W power consumption in post-layout simulation. The operational amplifier was submitted to the Tiny Tapeout ttsky25a shuttle, while the multiplier was separately designed using the IHP 130 nm BiCMOS process and submitted for fabrication through the UNIC-CASS 2026 program. The proposed low-power analog architecture enables continuous ESI monitoring and provides an artifact-correlated reference for wearable biosignal acquisition.

\end{abstract}

\vspace{-0.1cm}
\section{Introduction}

Wearable biopotential monitoring with dry-contact electrodes enables comfortable, long-term recording but is susceptible to motion artifacts caused by variations in electrode-skin impedance (ESI). Since these variations can overlap spectrally with the underlying biosignal, conventional filtering may attenuate physiological information along with the artifact. ESI-based artifact reference generation has therefore been investigated using both circuit and signal-processing approaches. Active-electrode implementations can provide direct impedance sensing but may degrade the common-mode rejection ratio (CMRR) of the recording front end, while signal-processing approaches can require additional sensing channels or computational resources \cite{pandey2022afe,nan2024comparative,phadikar2022automatic,hossain2022deep}. To overcome these limitations, Degen \textit{et al.} introduced a driven-right-leg (DRL)-based approach 
injecting a low-level excitation
through the DRL electrode, enabling continuous ESI monitoring while preserving the CMRR of the recording path \cite{degen2008continuous,degen2007improved}.


\begin{figure}[!t]
    \centering
    \includegraphics[width=\columnwidth]{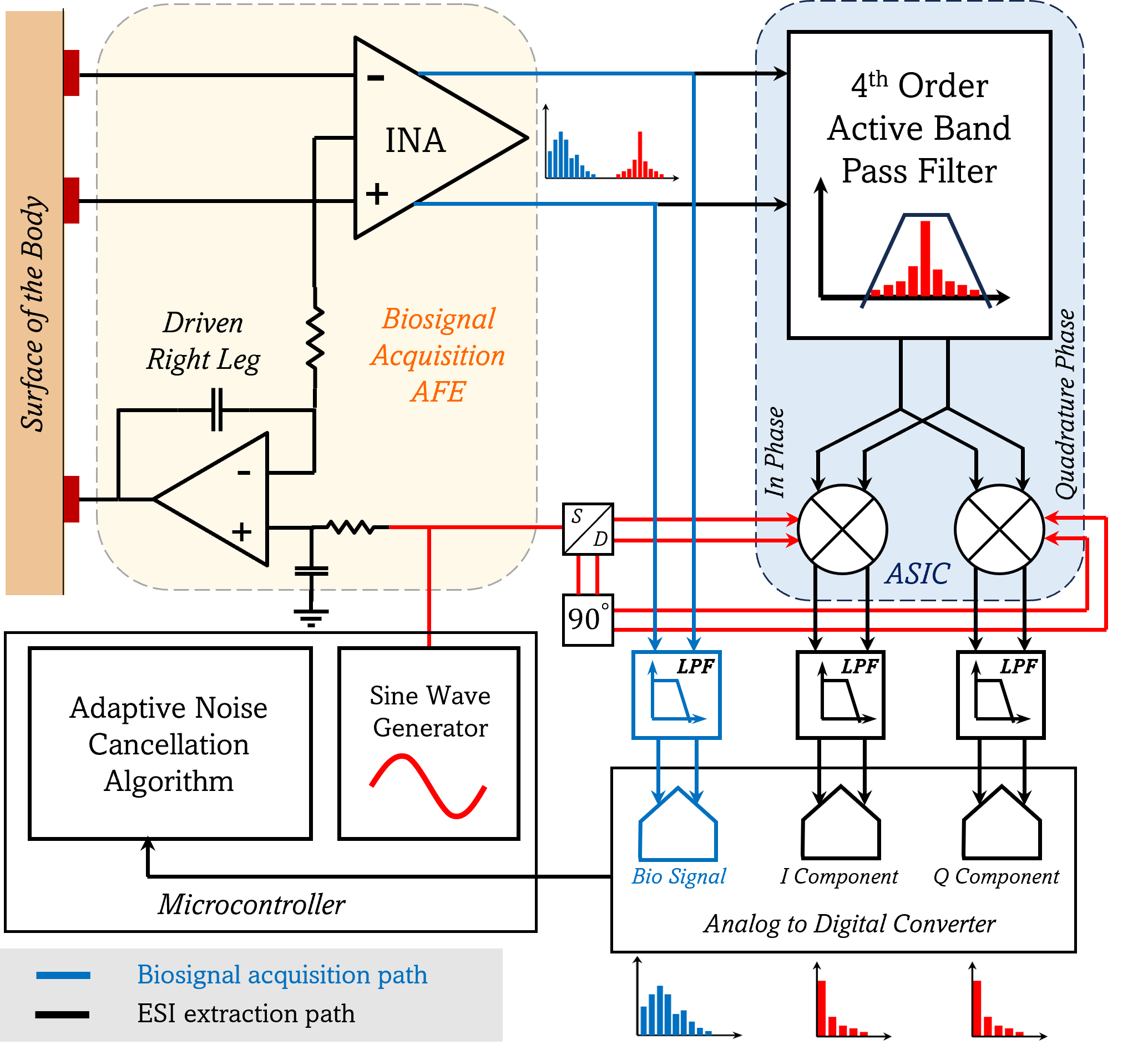}
    \caption{Overall architecture of the proposed ESI extraction system.}
    \vspace{-6mm}
    \label{fig:overall}
\end{figure}

We previously applied the DRL-based approach to a dry-contact ear-EEG system, as shown in Fig.~\ref{fig:overall}, where the DRL-injected excitation was sensed at the recording electrodes, isolated using a bandpass filter (BPF), and demodulated into in-phase (I) and quadrature (Q) components to obtain a low-frequency representation of ESI variation for nomalized least mean square (NLMS) based motion-artifact cancellation. The system achieved up to 92.8\% reduction in motion-artifact power while preserving alpha-band EEG activity and enabling real-time operation on an embedded microcontroller \cite{atapattu2026biocas}. However, the discrete implementation relied on off-the-shelf components, with the I/Q demodulation multipliers contributing significantly to power consumption, thermal dissipation, and PCB area. To overcome these limitations, this work presents an open-source CMOS custom IC that incorporates a fully differential BPF and two differential multiplier circuits for analog I/Q demodulation. The extracted low-frequency I/Q components can be sampled at a lower rate, while the integrated analog signal-processing block provides a reusable intellectual property for existing biopotential acquisition front ends \cite{guermandi2015active}. The operational amplifier was submitted to the Tiny Tapeout ttsky25a shuttle, while the multiplier design was submitted to the UNIC-CASS 2026 program. The proposed circuits are evaluated through schematic and post-layout simulations.

\section{System Architecture}
 
\subsection{Overall System Architecture}

\begin{figure*}
    \centering
    \includegraphics[
        width=\linewidth,
        height=\textheight,
        keepaspectratio
    ]{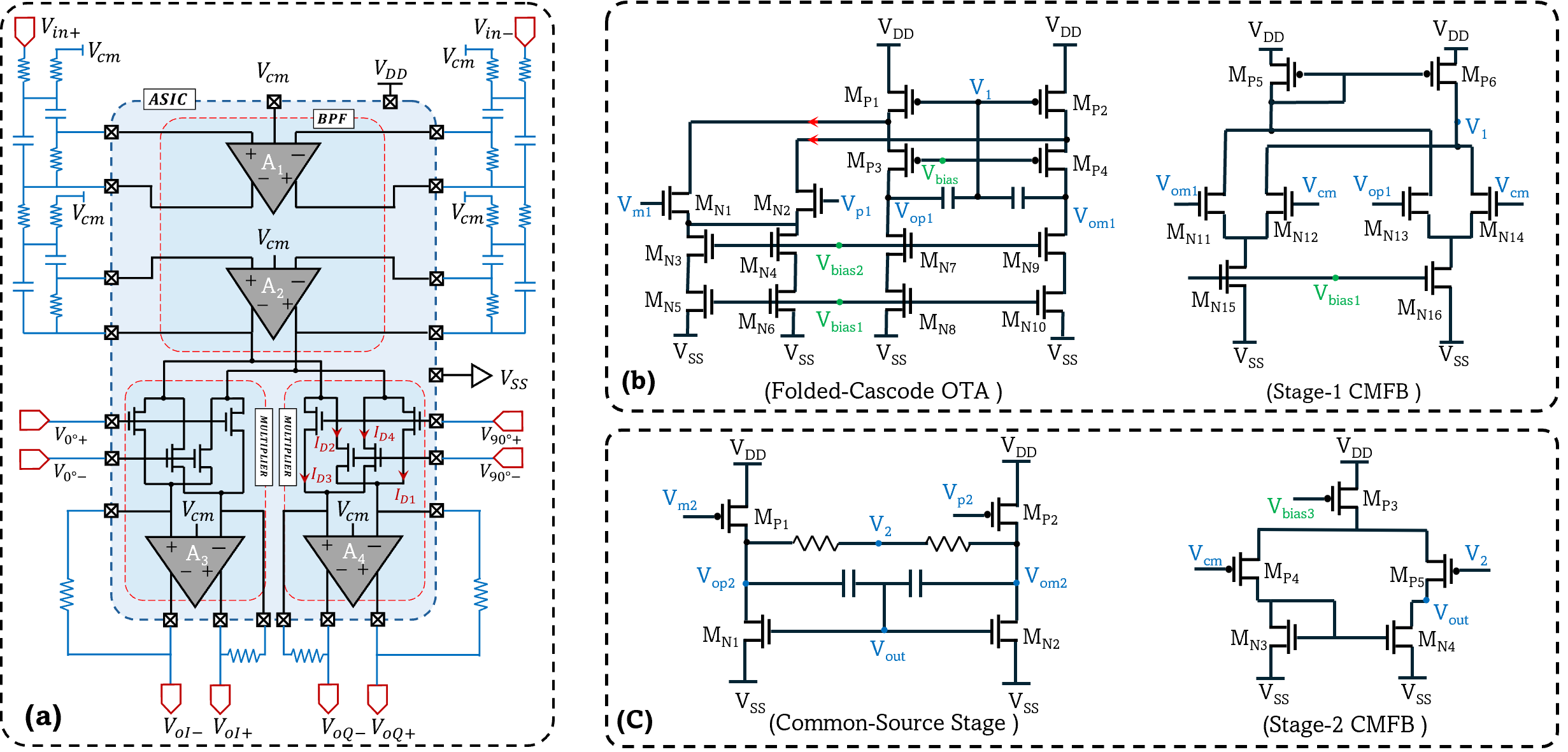}
\caption{Schematics of the proposed analog IC: (a) overall architecture comprising four fully differential operational amplifiers for BPF and I/Q multiplier channels; (b) folded-cascode operational transconductance amplifier (OTA) with its first-stage common-mode feedback (CMFB) circuit; and (c) common-source gain stage with its second-stage CMFB circuit.}
\vspace{-3mm}
    \label{fig:full_ic}
\end{figure*}




Fig.~\ref{fig:full_ic}(a) shows the proposed custom IC, comprising two fully differential operational amplifiers \(A_1\) and  \(A_2\) as two cascaded multiple-feedback (MFB) stages, used to implement a fourth-order BPF, followed by two identical multiplier blocks for I/Q demodulation. 
In this work, the filter is configured to extract the 1~kHz DRL stimulation signal using externally connected resistors and capacitors. These frequency-setting components are kept off-chip, allowing the center frequency and bandwidth to be adjusted at the system level without modifying the IC.

Each multiplier block uses a four-transistor
square-law multiplication core followed by a fully differential
amplifier~\cite{book}. The differential output of the multiplier is
\vspace{-1.5mm}
\begin{equation}
v_{\mathrm{out}}
= v_{op}-v_{om}
= R\left(i_{D1}+i_{D2}-i_{D3}-i_{D4}\right).
\label{eq:mixer_output}
\end{equation}
\vspace{-3mm}

\noindent
The four core-device currents which are in the linear region can be written compactly as

\vspace{-1.5mm}
{\small
\begin{equation}
i_{Dk}
=
\beta_k\!\left[
\left(
V_{GS}
+\alpha_k\frac{v_y}{2}
-V_{THk}
\right)
\left(\sigma_k\frac{v_x}{2}\right)
-\frac{1}{2}
\left(\frac{v_x}{2}\right)^2
\right]
\label{eq:mixer_currents}
\end{equation}
}
\vspace{-1.5mm}

\noindent
where $(\alpha_k,\sigma_k)=
\{(+1,+1),(-1,-1),(+1,-1),(-1,+1)\}$ for $k=1,2,3,4$.
Assuming identical devices,
$\beta_1=\beta_2=\beta_3=\beta_4=\beta$ and with matched threshold voltages, the
substitution of \eqref{eq:mixer_currents} into
\eqref{eq:mixer_output} cancels the common and square terms, yielding $v_{out}=R\beta\,v_xv_y$. The circuit reduces to the ideal four-quadrant multiplication for the I/Q
demodulation channels.


\begin{figure*}
    \centering
    \includegraphics[
        width=\linewidth,
        height=\textheight,
        keepaspectratio,
    ]{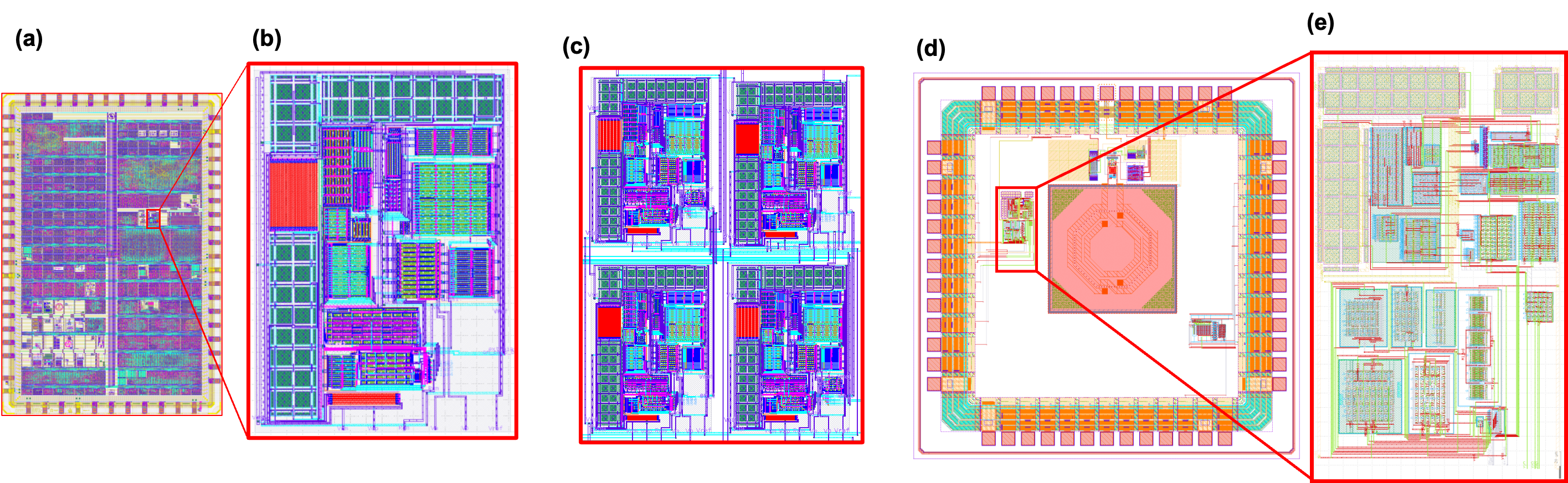}
\vspace{-0.6cm}
\caption{Physical implementation and tapeout layouts of the proposed circuits:
(a) complete Tiny Tapeout GDS layout;
(b) operational-amplifier submission and detailed layout;
(c) complete SKY130 custom IC integrating two bandpass-filter amplifiers and two I/Q multiplier channels;
(d) UNIC-CASS 2026 shuttle layout; and
(e) detailed multiplier layout in the IHP CMOS process.}
\vspace{-5mm}
    \label{fig:layout}
\end{figure*}

\subsection{Fully Differential Operational Amplifier Design}


 

The main building block of the custom IC is a two-stage fully differential operational amplifier, as shown in Fig.~\ref{fig:full_ic}. The amplifier is designed to provide the gain, bandwidth, and common-mode rejection requirements of the 1~kHz ESI extraction signal path. The first stage, shown in Fig.~\ref{fig:full_ic}(b), employs a folded-cascode operational OTA to provide high intrinsic gain with sufficient output-voltage swing. The differential input signal is amplified to produce the differential outputs $V_{op1}$ and $V_{om1}$. A  CMFB circuit monitors the output common-mode voltage and regulates it toward the reference voltage, $V_{cm}$, by controlling transistors $M_{p1}$ and $M_{p2}$. This feedback loop establishes the desired DC output common-mode level while preserving the differential signal path.

To increase the overall open-loop gain and provide sufficient drive for the subsequent circuitry, a fully differential common-source gain stage is cascaded with the folded-cascode OTA, as shown in Fig.~\ref{fig:full_ic}(c). The second stage introduces an additional output common-mode level and therefore employs a separate CMFB loop. Independent CMFB loops for the two stages allow their respective output common-mode voltages to be regulated independently, ensuring proper biasing and signal swing throughout the cascaded amplifier. Miller compensation capacitors are used between the two gain stages to improve amplifier stability and provide the required phase margin.

The bias voltages for the two gain stages and their corresponding CMFB circuits are generated using an on-chip beta-multiplier bias circuit with a startup circuit. An external bias-current input is also provided to facilitate circuit characterization and allow bias-current adjustment during evaluation.






\subsection{Layout}

The proposed circuits were laid out in Magic with emphasis on device matching and symmetry in the differential signal paths. Common-centroid placement, dummy devices, and symmetric routing were employed to reduce mismatch and parasitic asymmetry. Fig.~\ref{fig:layout}(a) shows the layout of the Tiny Tapeout submission, while Fig.~\ref{fig:layout}(b) presents the detailed layout of the fully differential operational amplifier, occupying a layout area of 0.04~mm$^2$. The complete SKY130 Application Specific IC (ASIC) layout is shown in Fig.~\ref{fig:layout}(c), integrating two fully differential amplifiers for the fourth-order BPF and two multipliers for the I/Q demodulation channels, with a total layout area of 0.24~mm$^2$. The multiplier was  selected for fabrication through the UNIC-CASS 2026 program, which provided a fabrication slot in the IHP 130nm BiCMOS process. The corresponding shuttle submission and detailed multiplier layout which designed separately are shown in Fig.~\ref{fig:layout}(d) and Fig.~\ref{fig:layout}(e), respectively.

\section{Results and Discussion}

\subsection{Post-Layout and System-Level Results}

The SKY130 operational amplifier and fourth-order active-RC BPF were evaluated through post-layout simulations in Ngspice using parasitic-extracted netlists, while the separately implemented IHP 130\,nm multiplier underwent Monte Carlo and PVT analysis. The SKY130 and IHP implementations were verified independently, with system-level evaluation performed using a schematic-level testbench. No silicon measurements of the complete extraction path are reported.

\begin{figure*}
    \vspace{-0.4cm}
    \centering
    \includegraphics[
        width=\linewidth,
        height=0.5\textheight,
        keepaspectratio
    ]{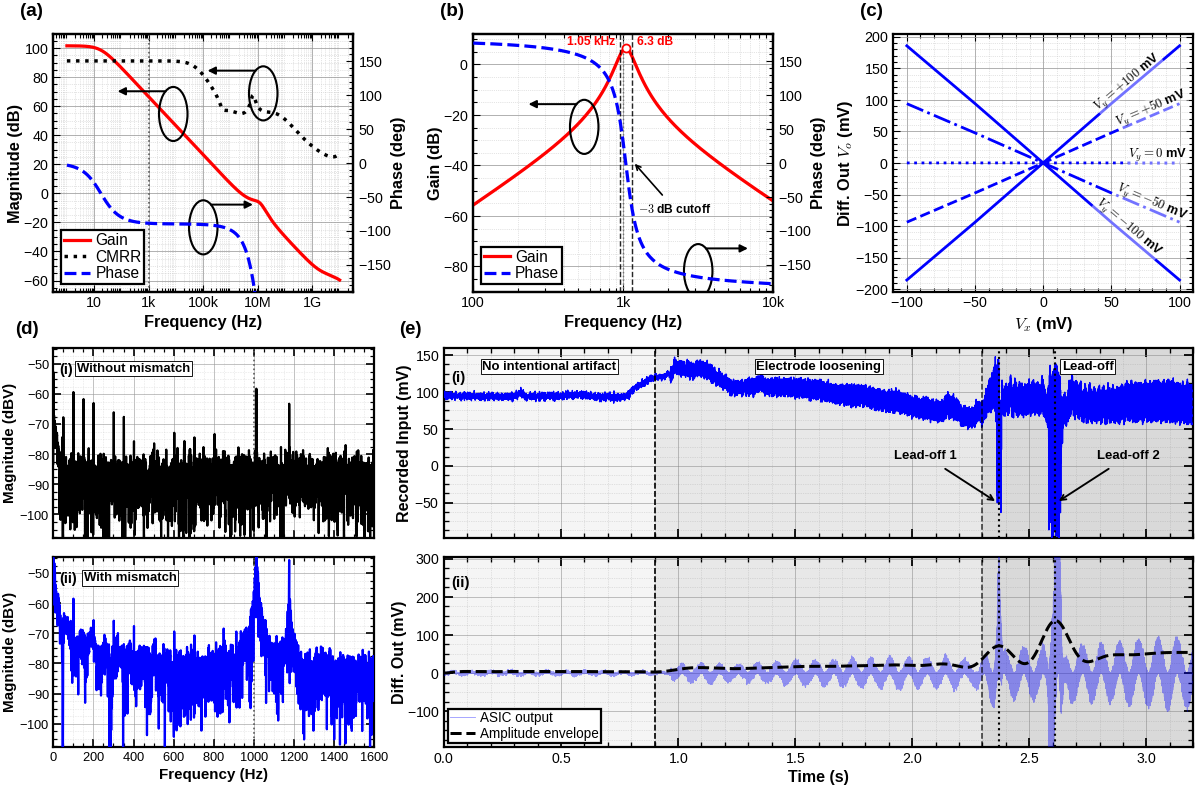}
    \vspace{-0.3cm}
\caption{Post-layout characterization of the proposed ASIC: (a) operational-amplifier gain, CMRR, and phase responses; (b) band-pass-filter gain and phase responses; (c) multiplier DC transfer characteristics; (d) FFTs of the recorded ECG-derived input during (i) the nominal-contact and (ii) electrode contact-variation intervals; (e) schematic simulations of full ASIC (i) recorded input showing electrode loosening and lead-off events; and (ii) corresponding simulated ASIC output.}
    \vspace{-3mm}
    \label{fig:post_layout_simulations}
\end{figure*}

With a 0.5\,pF capacitive load, the fully differential amplifier achieves approximately 100\,dB DC gain, 2.3\,MHz unity-gain bandwidth, and 52$^\circ$ phase margin, as shown in Fig.~\ref{fig:post_layout_simulations}(a). The post-layout CMRR is approximately 91\,dB at 1\,kHz. The complete SKY130 signal path has an estimated power consumption of 2\,mW at 1.8\,V. Table~\ref{tab:opamp_comparison} compares the amplifier performance with prior designs.

Fig.~\ref{fig:post_layout_simulations}(b) shows the post-layout response of the fourth-order MFB BPF, achieving 6.3\,dB peak gain at 1.05\,kHz, with $-3$\,dB frequencies near 934\,Hz and 1.15\,kHz, corresponding to a bandwidth of approximately 0.21\,kHz and $Q\approx4.9$. External frequency-setting components allow adjustment of the filter response.


Fig.~\ref{fig:post_layout_simulations}(c) shows the
simulated four-quadrant multiplier response for
differential input sweeps of $\pm100$\,mV, producing
approximately $\pm185$\,mV output.
In 1000-run schematic-level Monte Carlo analyses,
the multiplication coefficient exhibited greater
variation under device mismatch than process variation.
The maximum multiplication errors under process
variation and device mismatch decreased from
2.73\% and 3.40\% to 0.80\% and 0.81\%,
respectively, after per-run bilinear fitting,
indicating potential calibration benefits.
Post-layout Monte Carlo simulations showed multiplication-coefficient
variations of 1.24\% and 14.99\%, respectively. PVT analysis further revealed strong
temperature-dependent gain variation and increased
nonlinearity at the cold SS corner, highlighting
the importance of bias stability and potential
calibration requirements.

We further evaluated the complete signal path using a physically recorded ECG waveform from the analog front end of the developed system \cite{atapattu2026biocas}. The recorded waveform, including controlled variations in electrode contact, was converted into a piecewise-linear stimulus and used to excite the top-level IC testbench in Ngspice simulations. As shown in Fig.~\ref{fig:post_layout_simulations}(d), electrode-contact variation introduces increasing stimulus-related spectral components at 1 kHz in the recorded data, demonstrating the sensitivity of the proposed signal path to ESI changes. In the time-domain response of Fig.~\ref{fig:post_layout_simulations}(e), gradual electrode loosening produces increasing output modulation, while the two lead-off events generate pronounced transients. The low-pass-filtered output envelope follows the slowly varying ESI-related component, demonstrating its potential for continuous ESI monitoring and generation of an artifact-correlated reference for subsequent motion-artifact cancellation. The ECG waveforms were acquired using the custom device developed by the authors ~\cite{atapattu2026biocas}, digitized using an Analog Discovery board, and exported as CSV files for use as voltage sources in the simulation testbench.

\begin{table*}[!t]
\centering
\caption{Performance comparison of fully differential operational amplifiers.}
\label{tab:opamp_comparison}

\setlength{\tabcolsep}{7pt}

\resizebox{\textwidth}{!}{%
\begin{tabular}{lcccc}
\hline

\textbf{Parameter} &
\textbf{Ravasz \textit{et al.}~\cite{Ravasz2024916}$^{m}$} &
\textbf{Matthus \textit{et al.}~\cite{9177098}$^{m}$}&
\textbf{Adornes \textit{et al.}~\cite{10966307}$^{p}$} &
\textbf{This Work$^{p}$} \\

\hline

Process [nm] &
130 &
180 BCD &
130 (SKY130) &
130 (SKY130) \\

$V_{DD}$ [V] &
0.4 &
1.8 &
1.8 &
1.8 \\

DC Gain [dB] &
48 &
46 &
72 &
100 \\

UGBW [MHz] &
0.55 &
400$^{+}$ &
47.77 &
2.3 \\

Phase Margin [$^\circ$] &
-- &
-- &
55.46 &
52 \\

CMRR [dB] &
46 @ 1\,kHz &
190 @ 10\,kHz &
119.9 @ 1\,kHz &
91 @ 1\,kHz \\

Input Noise [$\mu$V/$\sqrt{\mathrm{Hz}}$] @ 1\,kHz &
-- &
0.08$^{s}$ &
0.275 &
0.008$^{s}$ \\

Power [$\mu$W] &
23.92$^{*}$ &
3000 &
219.6$^{*}$ &
500 \\

$C_L$ [pF] &
-- &
-- &
1 &
0.5 \\

\hline
\end{tabular}%
}

\vspace{0.3mm}
{\scriptsize
$^{m}$measured results;
$^{s}$schematic simulation; 
$^{p}$post-layout simulation; 
$^{+}$GBW calculated from DC gain and 3-dB bandwidth; 
$^{*}P=V_{DD}I_{DD}$.
}

\vspace{-3mm}
\end{table*}

\section{Conclusion}

This work presents a fully differential CMOS ASIC for continuous ESI mismatch extraction using a DRL-injected stimulus and analog I/Q demodulation. The proposed signal path integrates a fourth-order active-RC BPF and two differential multiplier channels for analog I/Q demodulation. Post-layout simulations demonstrate an opamp with 100 dB open-loop gain, 2.3 MHz unity-gain bandwidth, 52$^\circ$ phase margin, and 91 dB CMRR at 1 kHz. The complete signal path consumes approximately 2 mW from a 1.8 V supply, while system-level simulations (Fig.~\ref{fig:post_layout_simulations}(e)) demonstrate ESI variation tracking during electrode-contact changes. The opamp and multiplier were submitted separately for fabrication through Tiny Tapeout (SKY130) and UNIC-CASS 2026 (IHP 130 nm BiCMOS), respectively. Since the results are currently simulation-based, future work will focus on silicon characterization and comparison with post-layout simulations.

The authors gratefully acknowledge Tiny Tapeout and the UNIC-CASS 2026 program for supporting the fabrication.

\vspace{1cm}
\color{black}

\bibliographystyle{IEEEtran}
\bibliography{ref}

\end{document}